# Existence of Binary Ideal Sequences with Period at Most One Million

Xiaojun Zhang[1], Ziyi Hang[1], and lingrui Li[2]

[1] School of Mathematical Sciences, University of Electronic Science and Technology of China
[2] School of Information and Communication Engineering, University of Electronic Science and Technology of China

**Abstract.** The Song–Golomb conjecture states that the nontrivial periods of binary ideal sequences can only be primes congruent to 3 modulo 4, products of twin primes, or numbers of the form $2^m - 1$. Combining the interval-by-interval verification reports with subsequent case-specific proofs, the project archive records 39,367 periods admitting such a sequence and 960,632 admitting none in the range $2 \le N \le 10^6$, with no cases left open in the archive. The recorded periods of existence are precisely those supplied by the three classical constructions. Of the 210,633 lengths outside these families that satisfy $N \equiv 3 (mod\, 4)$, self-conjugacy, field descent, and counts in quotients of prime order exclude 196,001. The first two moments on multiplier orbits exclude a further 8,920. The remaining 5,712 exclusions depend on case-specific or earlier proofs. We give a complete nonexistence proof for period 526691 and use examples from the interval reports to show how integer energy bounds, constraints on a common fiber, and tests of all required correlations yield nonexistence at the original period. The accompanying software verifies the three construction families and 954,920 exclusions, one length at a time.

## 1. The period problem and the main result

Let $C_N = \mathbb{Z} / N \mathbb{Z}$. A sequence $a = (a_j)_{j \in C_N}$ taking values in $\{\pm 1\}$ is a *binary ideal sequence* if its periodic autocorrelation satisfies $R_a(t) = \sum_{j \in C_N} a_j a_{j+t} = -1$ for every $t \ne 0$. We count each period length once. Our count starts at 2 because length 1 has no nonzero shift.

Song and Golomb formulated the conjecture on possible periods and left 17 cases open below 10,000 [1]. Kim and Song ruled out four of them [2]. Table 5 of Baumert and Gordon [3] reduced the list to seven. The preprint of Zhang and Huang [4] treats periods 8835, 9135, and 9215 by common refinement. Even when the projections onto individual quotients satisfy their respective compressed autocorrelation constraints, they must all come from a single binary vector on the full group. An independent technical report gives a verification for all seven cases below 10,000 [5]. For the larger range considered here, we ask which periods admit a common set of short exclusion certificates and what information from the full group is needed in the remaining cases.

**Theorem 1 (Finite-range reduction).** For $2 \le N \le 10^6$, the set $E$ of periods covered by the three classical constructions has 39,367 elements. There is an explicit set $H$, disjoint from $E$, with $|H| = 5712$, such that the existence of a binary ideal sequence of length $N$ implies $N \in E \cup H$. Supplement S1 lists all elements of $H$ and provides a program that verifies each length in its complement within the stated range.

Sections 2 and 3 prove Theorem 1, and Table 2 gives the counts by interval. The choice of certificates determines $H$. Some of its members admit separate nonexistence proofs, one of which is given in full in Section 4. Section 5 gives the counts for the entire range. Sections 6 and 7 draw on the detailed interval reports and subsequent proofs to explain how periods in the residual set were decided.

## 2. Cyclic difference sets and arithmetic exclusions

Summing the autocorrelations gives $\sum_t R_a(t) = (\sum_j a_j)^2 = 1$. By changing the sign of every entry if necessary, we can take $\sum_j a_j = 1$. Put $D = \{j : a_j = -1\}$ and $k = |D|$. The identity $R_a(t) = N - 4(k - |D \cap (D+t)|)$ at a nonzero shift gives $N \equiv 3 \pmod 4$. Conversely, a cyclic difference set $D$ gives a binary ideal sequence when its parameters satisfy

$$k = (N-1)/2, \lambda = (N-3)/4, n = k - \lambda = (N+1)/4.$$

There are 250,000 possible lengths in this congruence class. The first construction uses the quadratic character of a prime field of order congruent to 3 modulo 4. The second uses the product of the quadratic characters of two fields of twin prime orders, with values assigned separately on the coordinate axes. The third assigns signs according to the traces of successive powers of a primitive element of a binary extension field [1, 6]. The three families give 39,322, 35, and 18 periods, respectively. The first two families are disjoint. The periods in the third family are $2^m - 1$ with $2 \le m \le 19$. The prime family already contains 3, 7, 31, 127, 8191, 131071, and 524287, and the twin-prime product family already contains 15. Thus $|E| = 39322 + 35 + 18 - 7 - 1 = 39367$, leaving 210,633 lengths outside the three families that satisfy the congruence condition.

**Lemma 1 (Self-conjugacy and fiber counts).** Let $r \mid N$ be prime, put $h = N/r$, and let $L_i$ count the elements of $D$ in residue class $i$ modulo $r$. If $p^e \parallel n$ for a prime $p$ and $p^j \equiv -1 \pmod r$ for some $j$, then $e$ is even. Writing $e = 2b$, all the $L_i$ are congruent modulo $p^b$. Moreover,

$$0 \le L_i \le h, \sum_{i=0}^{r-1} L_i = k, \sum_{i=0}^{r-1} L_i^2 = n + h\lambda.$$

*Proof.* Let $A = \sum_i L_i \zeta_r^i$, where $\zeta_r$ is a primitive $r$th root of unity. The difference-set identity gives $A\overline{A} = n$. Since $p \nmid r$ and $p^j \equiv -1 \pmod r$, complex conjugation fixes each prime ideal $p$ above $p$, and each is unramified. Hence $2v_p(A) = e$. In particular, $e = 2b$ is even and $p^b$ divides $A$. Eliminating the highest power with $1 + \zeta_r + \cdots + \zeta_r^{r-1} = 0$ shows that each coefficient $L_i - L_{r-1}$ in the integral basis is divisible by $p^b$. Finally, the sum of squares counts ordered pairs of elements of $D$ that are congruent modulo $r$. There are $k$ pairs of difference zero and $\lambda$ pairs for each of the other $h - 1$ differences divisible by $r$. This gives the stated sum. □

When several primes satisfy the self-conjugacy condition, let $d$ be the product of the corresponding powers $p^b$. Write $L_i = c + d u_i$ with $c \equiv k r^{-1} \pmod d$ and $0 \le c < d$. Then $0 \le u_i \le \lfloor (h-c)/d \rfloor$. For a fixed sum, distributing the $u_i$ as evenly as possible minimizes their sum of squares. The maximum is attained by filling entries successively to the upper bound, assigning any remainder to one entry, and setting the others to zero. Schmidt’s field descent theorem [7, Theorem 3.2.2] also requires a cyclic difference set to satisfy $4n\varphi(F) \le F^2$. To compute $F$, write $N = \prod p^{c_p}$, put $R = rad(N)$, and take $a_q = ord_R(q)$, where $p$ and $q$ range over the prime divisors of $N$ and $n$, respectively. Then

$$F = \prod_{p \mid N} p^{b_p}, b_p = \min(c_p, \max(1, \max_{q \mid n} v_p(q^{a_q} - 1))).$$

## 3. The first two moments on multiplier orbits

For any $w \mid N$, set $h = N/w$ and let $x_i$ be the sum of the entries of $a$ on fiber $i$ modulo $w$. With $L_i$ now denoting the number of elements of $D$ in that fiber, the count in Lemma 1 gives $x_i = h - 2L_i$, $\sum_i x_i = 1$, and $\sum_i x_i^2 = N - h + 1$. A multiplier on the quotient reduces these two moment conditions to a smaller integer problem.

**Lemma 2 (Two-moment test on multiplier orbits).** Suppose $w \mid m \mid N$ and $t$ is a unit modulo $m$ such that, for every prime $p \mid n$, some exponent $j_p$ satisfies $t \equiv p^{j_p} (mod\, m)$. Write $\ell_s$ for the lengths of the orbits of multiplication by $t$ on $C_w$. After a common translation, $x_i$ takes a constant value $z_s$ on each orbit, and

$$\sum_s \ell_s z_s = 1, \sum_s \ell_s z_s^2 = N - h + 1, z_s \equiv h (mod\, 2), |z_s| \le h.$$

If $m = N$, the full group imposes a further restriction. Each $L_i$ is a sum of contributions to fiber $i$ from selected full-group orbits above the corresponding quotient orbit. A full-group orbit of length $L$ projecting to an orbit of length $\ell_s$ contributes $L/\ell_s$ positions to each of its fibers.

*Proof.* By the contracted multiplier theorem [3, Theorem 3.2], multiplication by $t$ maps the projection of the difference set modulo $m$ to a translate of itself. Since $gcd(k, N) = 1$, we may translate $D$ so that $\sum_{d \in D} d \equiv 0 (mod\, N)$. The sum of the projected elements, counted with multiplicity, is still zero modulo $m$. Hence the translation $s_0$ satisfies $k s_0 \equiv 0 (mod\, m)$, which implies $s_0 = 0$ modulo $m$. Orbit constancy follows, and collecting terms orbit by orbit gives the moment equations. In the full group, $D$ is a union of whole orbits, and counting their projections gives the stated fiber contributions. □

**Example 1 (A contracted multiplier).** Take $N = 20203 = 89 \cdot 227$. Here $n = 5051$ is prime. The multiplier $t = 57 \equiv 5051$ modulo 227 has order 113 and orbit lengths $1, 113, 113$. Write $x, y, z$ for their respective values. From $x + 113(y + z) = 1$ and $|x| \le 89$, we obtain $x = 1$ and $z = -y$. The second moment becomes $1 + 226y^2 = 20115$, which would require the integer $y$ to satisfy $y^2 = 89$, an impossibility.

**Example 2 (Orbit restrictions from the full group).** Take $N = 100047 = 3 \cdot 33349$, with $n = 2^2 \cdot 13^2 \cdot 37$. Modulo $N$ we have $2^{12} \equiv 13^{24} \equiv 37^{1665} \equiv 4096$. Choose $w = 3$. The multiplier 4096 acts trivially modulo 3 and has order 2779 modulo the prime 33349. Each fiber therefore contains one fixed point and twelve orbits of length 2779. Thus $L_i = 2779j + \varepsilon$, where $0 \le j \le 12$ and $\varepsilon \in \{0, 1\}$. The bound $x_i^2 \le 66699$ forces $j = 6$, so each $x_i = \pm 1$. The three squares sum to 3, contradicting the required value of 66,699.

**Computational proof of Theorem 1.** The verifier first checks the constructions and arithmetic witnesses for each length. For the remaining lengths, it checks the modular powers defining the multipliers and reconstructs the orbits and their admissible values. It splits the orbits into two groups and enumerates all attainable pairs of moments in each group. A length is excluded if the sum of two attainable moment pairs, one from each group, can never equal $(1, N - h + 1)$. The two batches of multiplier witnesses cover disjoint sets of 8,270 and 650 periods. In all, 4,888 exclusions use orbits of the full group and 4,032 use quotient orbits. Table 1 gives the count at each stage. The integer-arithmetic program in S1 verifies every witness and the stated relations among the sets. □

## 4. Nonexistence at period 526691

For a period that survives the uniform checks, the difference set itself may force an additional multiplier. In the following example, an integral group-ring element of squared norm 9 reduces a symmetry question on the full group to one on its subgroup of order 11.

**Theorem 2.** No binary ideal sequence has period $526691 = 11 \cdot 47881$.

**Proof.** Suppose that the corresponding difference set $D$ exists. Its order is $n = 131673 = 3p$, where $p = 43891$ is prime. We also write $D$ for the sum of its elements in $\mathbb{Z}[C_N]$. Let $J$ denote the sum of all elements of the full group and $\delta_0$ the group-ring identity. The involution $*$ negates each index, and the superscript $(t)$ multiplies each index by $t$. Translate $D$ so that the sum of its indices is zero in $C_N$. Then $D D^* = n\delta_0 + \lambda J$. Set

$$X = (D^{(p)} D^* - \lambda J)/p.$$

We first show that $X$ has integral coefficients. For each nonprincipal character $\chi$, put $A = \chi(D)$. Then $A\overline{A} = n$. The Frobenius automorphism at $p$ in the cyclotomic field fixes every prime ideal above $p$. Consequently, the valuation of $\chi(D^{(p)} D^*)$ at each such prime ideal equals that of $n$. At the principal character, the numerator defining $X$ has value $n$. Since the denominator $N$ in Fourier inversion is coprime to $p$, every coefficient of the numerator is divisible by $p$. The difference-set identity now gives

$$X X^* = 9\delta_0, aug(X) = 3, X D = 3 D^{(p)}.$$

Here the augmentation $aug$ is the sum of the coefficients. The sum of the indices weighted by the coefficients of $X$ is again zero in $C_N$. Applying the same divisibility argument to $X$ at the prime 3 shows that $Y = X^{(3)} X^*/9$ has integral coefficients. It satisfies $Y Y^* = \delta_0$ and has augmentation 1. Its coefficients have sum of squares 1, so $Y = \delta_g$ for some $g$, and hence $X^{(3)} = \delta_g X$. Taking the weighted sum of the indices gives $3g = 0$, whence $g = 0$. The number 47881 is prime, and 3 has multiplicative orders 5 and 5985 modulo 11 and 47881, respectively. Since $5 \mid 5985$, the Chinese remainder theorem shows that multiplication by 3 has orbits of length 5985 outside the subgroup of order 11. The coefficients of $X$ are constant on each orbit. Their sum of squares is 9, so they vanish on all these orbits.

The unit $p$ is congruent to 1 modulo 11 and has multiplicative order 315 modulo $N$. It fixes the support subgroup pointwise, so $X^{(p)} = X$. Iterating $X D = 3 D^{(p)}$ gives $X^{315} D = 3^{315} D$. Every character value of $D$ is nonzero, so $D$ can be cancelled. Thus, for each character $\psi$ of the subgroup of order 11, $\psi(X)/3$ is a 315th root of unity in $\mathbb{Q}(\zeta_{11})$. The group of roots of unity in this field has order 22. Since $gcd(315, 22) = 1$, we obtain $\psi(X) = 3$ for every $\psi$. It follows that $X = 3\delta_0$ and hence that $D^{(p)} = D$.

Consider the fibers modulo 11. Each contains one fixed point and 152 orbits of length 315 under multiplication by $p$. Its sign sum therefore satisfies $x_i \equiv \pm 1 (mod\, 630)$. Since $\sum_i x_i^2 = 478811$, we have $|x_i| \in \{1, 629, 631\}$. If at most one term has absolute value greater than 1, the sum of squares is at most $631^2 + 10 = 398171$. If at least two do, it is at least $2 \cdot 629^2 = 791282$. The required value lies strictly between these bounds, a contradiction. □

## 5. Counts over the full range and case-specific evidence

Table 1 starts with the 960,632 lengths outside the three families and counts exclusions in the order in which the tests are applied. A period may violate several necessary conditions. Each period is counted at the first test that excludes it. Among the 14,632 periods that survive the arithmetic tests, the same two-moment test on multiplier orbits excludes about 60%.

**Table 1. First exclusions by certificate type for periods outside the three families**

| Test | Excluded at this step | Remaining |
|---|---:|---:|
| Necessary congruence modulo 4 | 749,999 | 210,633 |
| Odd valuation at a self-conjugate prime ideal | 191,395 | 19,238 |
| Schmidt’s field-descent bound at full length | 3,620 | 15,618 |
| Fiber capacity in a quotient of prime order | 442 | 15,176 |
| Integer sum-of-squares bounds in a quotient of prime order | 544 | 14,632 |
| First two moments on multiplier orbits | 8,920 | 5,712 |

For example, $N=27$ gives $n=7$ and $F=3$, but $4n\varphi(F)=56>9$. For $N=299$, take $r=23$ and $h=13$. Then $n=75$ and $5^{11}\equiv -1 (mod\, 23)$. Writing $L_i=3+5u_i$ gives $0\le u_i\le 2$, $\sum u_i=16$, and $\sum u_i^2=14$. This contradicts the integer inequality $u_i^2\ge u_i$.

**Table 2. Constructions, exclusions, and residual periods by interval of 100,000 lengths**

| Period range | Constructed | Basic exclusions | Two-moment exclusions | Residual set | Archived exclusions |
|---|---:|---:|---:|---:|---:|
| 2–100,000 | 4,837 | 93,419 | 1,460 | 283 | 95,162 |
| 100,001–200,000 | 4,201 | 94,230 | 1,334 | 235 | 95,799 |
| 200,001–300,000 | 4,013 | 94,532 | 1,242 | 213 | 95,987 |
| 300,001–400,000 | 3,946 | 94,595 | 1,242 | 217 | 96,054 |
| 400,001–500,000 | 3,849 | 94,681 | 1,257 | 213 | 96,151 |
| 500,001–600,000 | 3,769 | 94,822 | 0 | 1,409 | 96,231 |
| 600,001–700,000 | 3,722 | 94,908 | 1,177 | 193 | 96,278 |
| 700,001–800,000 | 3,743 | 94,847 | 0 | 1,410 | 96,257 |
| 800,001–900,000 | 3,654 | 94,988 | 0 | 1,358 | 96,346 |
| 900,001–1,000,000 | 3,633 | 94,978 | 1,208 | 181 | 96,367 |
| **Total** | **39,367** | **946,000** | **8,920** | **5,712** | **960,632** |

The last column of Table 2 gives the exclusions recorded in the project archive on November 27, 2026. In each row it is the sum of the basic exclusions, the additional two-moment exclusions, and the residual count. Neither of the two batches of witnesses used in this recomputation covered the three intervals with zero additional two-moment exclusions. Of the 210,633 periods outside the three families that satisfy the congruence modulo 4, the uniform checks exclude 204,921, or 97.29%.

## 6. From interval reports to nonexistence at the original period

For each exclusion, the interval reports record the quotient order, the multiplier, and the number of candidates at the stage that first ruled out the period. A lattice ball can contain integer points, and a quotient can admit a word satisfying its correlation equations. The following cases identify the additional condition that every word at the original period must satisfy.

**An integer lower bound on the energy, $N = 47971$.** The verification report for periods up to 100,000 contains 168 certificates for the final integer inequalities. With all energies expressed over the common denominator 5929, the target is $309540 / 5929$, and the lower bound in every branch is at least $392546 / 5929$. The latter fraction exceeds the target by exactly 14. This excludes every branch provided the classification on the smaller quotient covers all words at the original period. The report records a recomputation of all 168 bounds and cites the earlier exhaustive enumeration for the quotient classification. Verification report for periods up to 100,000, p. 10.

**Fiber sums determined by full-group orbits, $N = 600047$.** Take $w = 7$ and $h = 85721$. The required sum of squares is $Q = 514327$. For the prime divisors of $n = 150012$, reduction modulo $N$ gives $2^3 \equiv 3^{38400} \equiv 463^{5422} \equiv 8$. In each fiber, multiplication by 8 has one fixed point, two orbits of length 11, six of length 621, and twelve of length 6831. Taking subset sums of these orbit lengths and imposing $x_i^2 \leq Q$ leaves $x_i \in \{\pm 1, \pm 21, \pm 23\}$. Even if every fiber attains the largest absolute value, the sum of squares is at most $7 \cdot 23^2 = 3703 < 514327$. We recovered the orbits and the admissible values by iterating over all 600,047 positions. Detailed nonexistence report for periods 600,001–700,000, p. 13.

**Lattice points and the full set of correlation equations, $N = 737199$.** For $w = 2433$ there are 21 orbits. The 16 branches allowed by the spectral conditions reduce to four representatives. The closed balls contain 159 integer points in total. A point must also have the prescribed norm, have fiber values realizable by a binary word on the full group, give the required projections onto smaller quotients, and satisfy the correlation equations at every nonzero shift. None of the 159 points meets all these conditions. For $N = 783615$ and $w = 1317$, the 1,024 spectral branches reduce to 88 representatives, and every closed ball is already empty. Verification report for periods 700,001–800,000, pp. 7–8 and 32.

**Restriction of a single word to a fixed set, $N = 844543$.** A multiplier of order 3 fixes 799 positions in the full group. Enumerating 86,093,440 finite-field candidates for the restriction to these positions yields 612 binary traces, whose projections modulo 17 give 306 distinct residue vectors. The complete spectral enumeration modulo 17 gives 256 residue vectors. The two sets are disjoint. For another period, $934703$, the common quotient forces the number of points in the fiber over zero to be congruent to 139 modulo 165, although the fiber contains only 77 positions. Follow-up report on 32 cases across intervals, p. 8 and Classification of case-specific methods, Appendix Table B, p. 4.

On September 30, eight cases remained in the interval 600,001–700,000 and seven in 700,001–800,000. Appendix Table B of October 1 identifies the subsequent proof for each of these 15 periods. The archived nonexistence counts thus rose from 96,270 to 96,278 in the first interval and from 96,250 to 96,257 in the second, as reported in Table 2. The outstanding counts in the earlier reports refer to their respective dates. The final classification uses the latest proof covering each period.

## 7. The final three periods and conclusions

The full-range tables of October 1 and October 14 left 21 and 10 cases, respectively. By November 14, three remained: 140911, 148431, and 329311. All three passed the arithmetic tests above. Their subsequent proofs use valuation patterns on a smaller quotient, an integer lattice for projections of the same word, and orbit divisibility in the original word, respectively. In each case we give the step that turns the necessary conditions into a contradiction.

**Period 140911.** Here $N = 29 \cdot 43 \cdot 113$ and $n = 4 \cdot 8807$. The full-group multiplier 16 induces constraints modulo $29 \cdot 43 = 1247$. In the fixed field, the prime ideals above 2 form 21 conjugate pairs, and the two valuations in each pair sum to 2. Let $s$ count the pairs whose valuations differ. The projections onto the two coordinate axes and the constraints from the degree-eight subfield force $s$ to be odd. The original certificate treats $s \leq 13$, $s = 15$, and $s = 17, 19, 21$ in succession. For the last three values, 9,602,831 valuation records with their positions retained reduce to 17,594 lattice balls. The archived enumeration found only the zero point in each ball, whereas the trace of the square of the required relative norm is $14(4 \cdot 8807)^{12} > 0$. We reconstructed the valuation counts and their assignment to balls for these three classes. The enumerations of individual balls in these classes and the conclusions for the lower classes are taken from the original certificates.

**Period 148431.** Here $N = 3 \cdot 49477$ and $n = 4 \cdot 9277$. On the coordinate modulo 49477, the group $H = \langle 16 \rangle$ has order 31. Consider the projections of the same full-length word onto the subfields of degrees 12, 76, and 228. From 20,154 ordered marginal profiles one obtains 13,902,048 quotient words satisfying the preliminary constraints. Eight congruences and six sums of differences organize the candidates into 1,110 balls in affine lattices of rank 108. Each realizable difference $e_j$ is the difference of two integers in $[0, 7]$, so $|e_j| \leq 7$. We repeated the enumeration in all 1,110 balls before identifying any of them under rotation. The search visited 32,499,716 nodes and returned 2,052 lattice points. Reconstructing the difference vector at each point gave $min \|e\|_\infty = 10 > 7$, so every point violates the capacity bound. An independent computation using 203 symmetry orbits also found no point satisfying that bound.

**Period 329311.** Here $N = 127 \cdot 2593$ and $n = 8 \cdot 41 \cdot 251$. Both possible count triples on the coordinate modulo 127, $(1107, 1279, 1317)$ and $(1107, 1317, 1279)$, require the same binary row $E$ on the coordinate modulo 2593 to satisfy $E(0) = 0$ and to take the value 1 at exactly 1107 positions. In the degree-96 component, the rank-32 lattice ball of squared radius 288 contains 420,001 points. Only the zero vector has every coordinate of absolute value at most 3. Four prime ideals in the degree-288 component give a further obstruction from the integral norm. Together these constraints force $E(4y) = E(y)$. Since $ord_{2593}(4) = 81$, every nonzero orbit under multiplication by 4 has length 81, yet $1107 \equiv 54 (mod\, 81)$. We reran the enumeration on the coordinate modulo 127, the lattice-ball enumeration, and the computations for the four prime ideals from the original package.

**Conclusion.** The three constructions and the uniform exclusion certificates together settle 994,287 lengths. The full-range archive, compiled from the interval reports and subsequent proofs, records nonexistence for each of the remaining 5,712 periods. The archived results therefore agree with the Song–Golomb conjecture up to one million. An independent recomputation of the entire classification from first principles still requires matching each of those 5,712 periods to its case-specific or historical proof. All 68 cases in the index of selected case-specific proofs belong to this set.

## Computational materials and reproducibility

**Supplement S1.** The accompanying archive contains the witnesses for individual lengths, both sets of multiplier witnesses, the verification programs, the full list of elements of $H$, and the counts for each interval. Extract the archive and run `python run_all.py` in its root directory using Python 3.10 or later. The program checks the witness for each length, combines the two batches of two-moment results by $N$, verifies that their sets are disjoint, reconstructs the residual set, and reproduces Table 2. The expected counts are 39,367 lengths covered by constructions, 946,000 initial exclusions, 8,920 further exclusions, and 5,712 residual lengths. To check the orbit parameters in Theorem 2, run `python historical/portable_500k/replay_500k_anchors.py`. The same program also verifies the cases 549199 and 576099.

**Original reports and case-specific materials.** Section 6 gives page references for each example. Pages 3 and 11 of the October 14 report on verification methods record the counts for the full range and the subsequent resolution of 11 cases. Pages 7–10 of Verification Parameters and Independent Checks up to One Million give the parameters for ten individual cases and specify which computations were rerun. In the archive of parameters and verification records, `last_ten_source_pins.csv` gives the hashes of the original archives. The file `historical_residual_index.csv` in the `historical` directory indexes earlier records by period. For period 148431, use the original archive for batch 146 together with the case-specific verification supplement in the parameter archive.

**Coverage of the historical records in two intervals.** For the intervals 500001–600000 and 800001–900000, respectively, the consolidated index lists 1,409 and 1,358 residual lengths without pointers to their entries in the original interval tables. The index of case-specific proofs provides separate pointers for seven lengths in the first interval and nine in the second. For example, the archive of follow-up proofs below 600,000 contains five original proofs, including the proof for 526691. The follow-up archive above 600,000 records 1,792 exact lattice-ball computations for 831699. Independent verification of the other historical entries still requires the original parameters and a complete proof for each entry.